# From Structural Stabilization to Phase Transformation: the Role of Antiphase Boundaries in $\gamma$-$Ga_2O_3$

Ildikó Cora[1*], Péter Vancsó[1], András Kovács[2], Márton Szendrő[1], Zsolt Fogarassy[1], Augustinas Galeckas[3], Alexander Azarov[3], Andrej Kuznetsov[3], Béla Pécz[1]

[1]Institute of Technical Physics and Materials Science, HUN-REN Centre for Energy Research, Budapest, Hungary

[2]Ernst Ruska-Centre for Microscopy and Spectroscopy with Electrons, Forschungszentrum Jülich, 52425 Jülich, Germany

[3]Centre for Materials Science and Nanotechnology, University of Oslo, Oslo, Norway

Corresponding author e-mail: cora.ildiko@ek.hun-ren.hu

## Abstract

Ion implantation can drive unconventional phase transformations in wide-bandgap oxides, yet the atomic-scale mechanisms linking defect formation to polymorph stability remain poorly understood. In this work Ni implantation into $\beta$-$Ga_2O_3$ produces an epitaxial cubic $\gamma$-phase containing a dense network of {100} antiphase boundaries (APBs). Combining multi-zone-axis transmission electron microscopy, atomic-resolution HAADF-STEM, three-dimensional structural reconstruction and density functional theory (DFT), the atomic structure and energetic stabilization of these boundaries are determined. Ga vacancies preferentially order at APBs, whose local polyhedral topology closely resembles a characteristic layer of $\beta$-$Ga_2O_3$. This structural correspondence provides a pathway for the $\gamma \rightarrow \beta$ phase transformation, with the APB geometry dictating the orientations of emerging $\beta$ nanocrystals at 700–800 °C. At 1100–1200 °C, Ni segregates into stable $\gamma$-$NiGa_2O_4$ spinel relicts as the $Ga_2O_3$ layer recrystallizes into $\beta$-$Ga_2O_3$. Furthermore, the calculated electronic bandgap associated with APBs closely matches the measured optical bandgap. Our results uncover APB-mediated transformation pathways in defect-spinel $Ga_2O_3$ and establish vacancy-rich APB networks as key structural motifs governing polymorph stability, strain evolution, and high-temperature phase selection, highlighting phase engineering as a promising route to tailoring the optical properties of ultrawide-bandgap oxides.

# 1. Introduction

Gallium oxide ($Ga_2O_3$) as an ultrawide-bandgap semiconductor has attracted significant research attention over the past decade owing to its exceptional material properties and broad technological potential[1], making $Ga_2O_3$ a promising candidate for a wide range of applications, including power electronics and optoelectronic devices operating in the deep-ultraviolet (UV) spectral region.[1-4] A further advantage of $Ga_2O_3$ is its polymorphism, as it can crystallize in several distinct phases with different crystal structures[5-8] and, consequently, different physical properties. Among these, the monoclinic β (C2/*m* s.g.) phase is the thermodynamically stable form under ambient conditions, whereas the rhombohedral α ($\mathrm{R}\bar{3}c$), the cubic defect spinel-type γ ($\mathrm{F}d\bar{3}m$), the orthorhombic κ ($\mathrm{P}na2_1$), and the bixbyite-like cubic δ ($\mathrm{I}a\bar{3}$) phases are all metastable[6-9]. This structural diversity offers additional opportunities for tailoring material functionality[10], for instance through the fabrication of heterostructures or multilayers composed of different $Ga_2O_3$ polymorphs.

Polymorph stability is classically governed by temperature and pressure. However, recent studies have demonstrated that the β-to-γ phase transformation in $Ga_2O_3$ can also be driven by disorder-induced ordering under ion irradiation[11–13]. Remarkably, this transition is initiated only after a critical disorder threshold is reached[14] leading to the formation of a well-defined γ/β bilayer structure with a sharp interface. Such multilayer architectures have demonstrated outstanding radiation tolerance, with degradation primarily limited to stoichiometry-related lattice distortions induced by implanted ions[13]. Building on these findings, the potential of γ-$Ga_2O_3$ for radiation-hard electronic devices has recently been demonstrated in Schottky diode structures.[15]

Despite this progress, the atomic structure of the implantation-induced γ phase, and the mechanism by which it transforms back to β-$Ga_2O_3$, remain unresolved. γ-$Ga_2O_3$ is generally described as a defect spinel structure. In spinel structure-type (referred to as ‘SP’ hereafter, $MgAl_2O_4$, $\mathrm{F}d\bar{3}m$, $a_0$=8Å) both 8a ($Mg^{2+}$) and 16d ($Al^{3+}$) Wyckoff sites are fully occupied, where the cation anion ratio is 3:4. In γ Ga:O is 2:3, therefore vacancies must be introduced into the structure. The ordering of the vacancies/Ga atoms in the structure remains an open question. There are several published structure determinations on γ-phase[6,16-19]. All of them report further occupancy of other Wyckoff-sites in the $\mathrm{F}d\bar{3}m$ s.g. like 48f or simultaneous occupancy of 8a – 8b and 16d – 16c sites with low probability.

Similar issue is observed among Al- and Fe-oxides with defect spinel-related structures. Models with randomly distributed, partially ordered and fully ordered vacancies have all been reported. **Table S1** summarizes all these structures. Besides structural diversity, defects are inherent part of spinel-type materials. Twinning (spinel law, mirror or 2-fold rotation)[e.g. 20-21], stacking faults[*e.g.* 21], antiphase boundaries (APB)[21-28] are typical phenomena and they play a particularly significant role in defect-spinels.

All structure determinations of the $\gamma$-$Ga_2O_3$ and on most of the Al-and Fe- oxides were done by classical methods like X-ray, synchrotron or neutron diffraction studies, where the excited volume is at least a few $\mu m^3$ assuming the single crystal or single phase nature of the sample, in spite of the fact that in these materials nano scale effects (twinning, defects like antiphase boundaries, structural inhomogeneities, presence of other polymorphs, etc.) are common and a natural feature. Therefore, transmission electron microscopy is essential for revealing the real structure of the material. Several works reported the presence of APBs in implanted $\gamma$-$Ga_2O_3$ [11,25-28], however the deep, detailed, crystallographic study involving the reconstruction in 3D is lacking.

In this work, we develop a 3D structural model of the $\gamma$ phase formed from $\beta$ by Ni implantation by comparing our experimental observations with a comparative analysis of previously reported vacancy-ordering schemes in Al- and Fe-oxides. By comparing the structural model-based density functional theory (DFT)-predicted and experimentally measured properties we aim to understand how the structural characteristics influence the functional properties (like optical bandgap) of the material.

## 2. Results

### 2.1 As-implanted and 300°C annealed samples

To construct a reliable 3D structural model, we examined the samples along several main zone axes, like $[001]^{SP}$, $[110]^{SP}$, $[1\bar{1}0]^{SP}$,$[111]^{SP}$,$[112]^{SP}$ by selected-area electron diffraction (SAED), high-resolution TEM (HRTEM), energy-dispersive X-ray spectroscopy (EDS) and, conventional scanning transmission electron microscopy (c-STEM). All the samples were also examined in $[110]^{SP}$ projection by atomic resolution high-angle annular dark-field (HAADF)-STEM, since this zone axis is particularly informative for spinel-type structures.

Implantation induced phase transformation of the upper ~320 nm thick part of the single crystalline $\beta$ layer was confirmed by TEM (**Figure 1a-b**) and also by earlier works[11,25-28]. The outlook of the as implanted and the 300°C annealed samples were very similar. SAED patterns acquired and FFTs calculated from HRTEM images taken from the thinnest part of the sample from more zone axis fulfil the $\mathrm{F}d\bar{3}m$ s.g. symmetry with no detectable extra ordering (superstructure) reflections (Figure 1c, **Figure S1)**. Besides, in the sample annealed at 300°C, however, broad diffuse maxima were appeared along the $[100]^{SP}$ and $[010]^{SP}$ directions in the $[001]^{SP}$ projection; their origin is discussed below.

Atomic resolution HAADF STEM images in [110] projection (Figure 1d) revealed 4 different characteristic “patterns”. Pattern #1 looks like/resembles an ideal spinel projection. Patterns #2 and #3 show stripes parallel to $(\bar{1}11)^{SP}$ and $(1\bar{1}1)^{SP}$, respectively. Pattern #4 is showing some kind of “orthorhombic” appearance. This raises the question of whether these patterns represent different ordering schemes in the material or are they a product of overlapping domains which are connected by faults (like twinning (mirror or rotational), antiphase boundary, etc.) or overlapping of differently ordered domains.

First, symmetry search and averaging by CRISP software package[29] was applied for the “normal” spinel-like pattern #1 (Figure 1d, #1, **Figure S2**). The p1 symmetry averaged image of the as-implanted sample show that the two tetrahedral (T) positions are slightly differ by only ~4-5% in density (**Table S2**), which is close to the uncertainty of this method taking into account experimental conditions. The highest 2D symmetry with acceptable reliability (RA% ~3, φRes% ~5) is *cmm*, that is coherent with the $\mathrm{F}d\bar{3}m$ space group symmetry. It is also noted that octahedral (O) position is slightly vacant compared to the T positions with ca. 10%, which is supported by a series of HAADF image simulations (**Table S3**). In case of the 300°C annealed sample the T positions differ by less than 1%, and the highest 2D averaged symmetry was found to be *cmm* again, and the T- O difference remains the same (~10%).

Striped patterns #2 and #3 can be produced by two domains overlapping from $[110]^{SP}$ direction that are connected by an APB at (100) with ¼ [101] (**#3**)or at (010) with ¼ [011] shift (**#2**) (Figure 1e). Similar pattern was attributed by several authors[11,25-28] connected to APBs, however the atomic structure of these APB has not been revealed. The projected $[110]^{SP}$ HAADF image is the same, when two APBs are imaged in overlap. Similar patterns are also observed along the [434] zone axis of $\delta^3$-$Al_2O_3$ and the $[43\bar{2}]$ zone axis of $\delta^4$-$Al_2O_3$, raising the question of whether the observed features originate from ordered domains or from the presence of APB. These special ordering schemes with their own s.g. symmetries suppose the presence of weak but detectable extra reflections, however no extra ordering reflections could be detected, therefore these vacancy ordered structure types like: δ phases[22-24], maghemite-type ordered or partially ordered phases (Table S1) can be excluded.

For further confirmation, we compared symmetry averaged experimental HAADF STEM image with image simulations for overlapping domains of maghemite-type (e.g. $P4_32_12$ s.g.) structure and for $\mathrm{F}d\bar{3}m$ in $[001]^{SP}$ projection (**Figure S3**). Only the $\mathrm{F}d\bar{3}m$ simulation matches the experimental image, which also does not confirm the maghemite-type vacancy ordering.

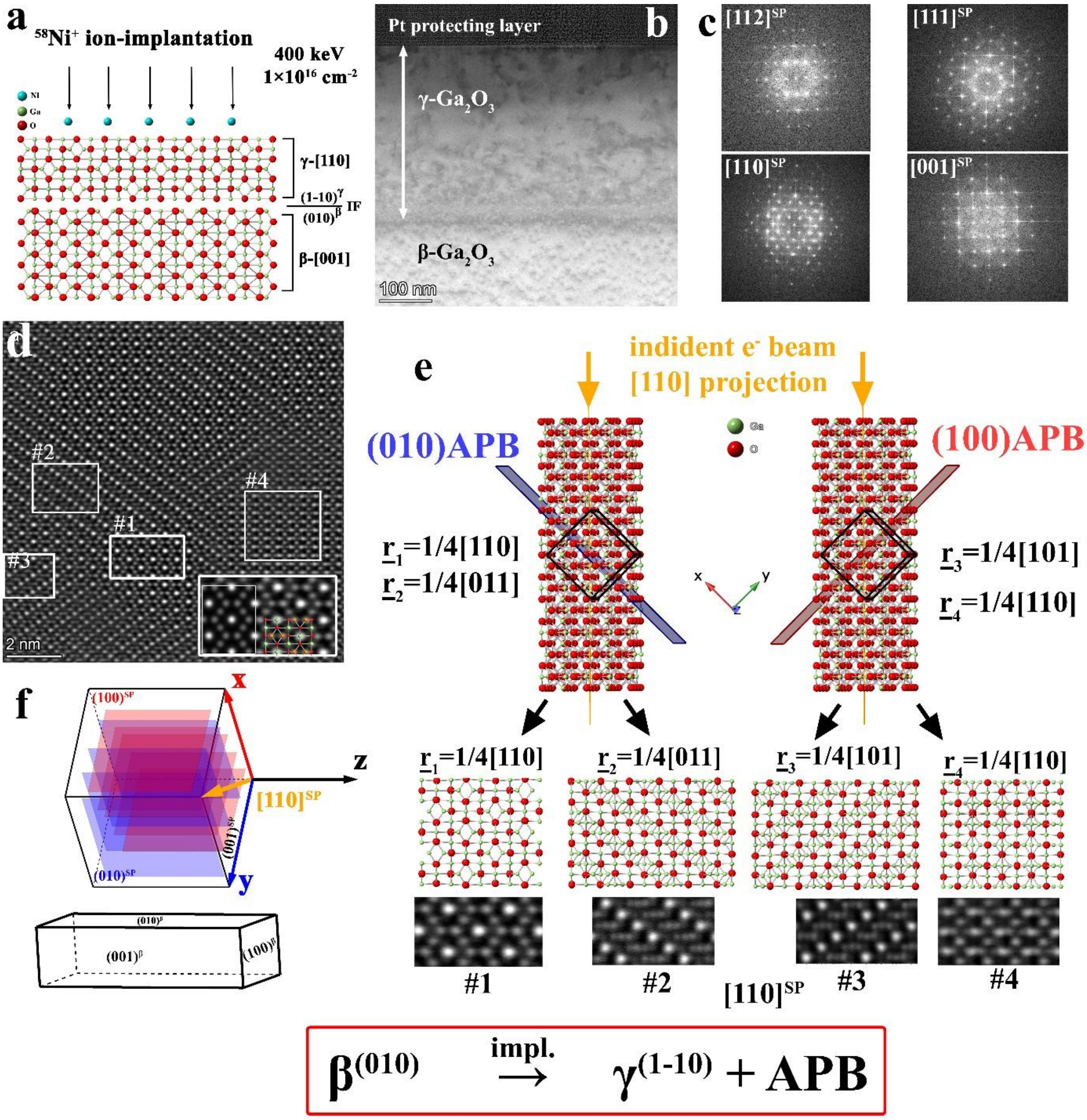

**Figure 1: Implantation caused APB defects. a)** Schematic view and sample orientation of implanted sample. **b)** Overview HAADF STEM image from the as implanted sample showing of the phase transformation of the upper ca. 320 nm part of the sample. **c)** FFTs calculated from HRTEM images from multizone axis. Diffuse scattering is presented, but no ordering reflection could be detected confirming the $Fd\bar{3}m$ s.g. symmetry of the transformed γ layer. **d)** Atomic resolution HAADF STEM image from the as-implanted (**a**) sample in $[110]^{SP}$ projection showing 4 characteristic “patterns”: **#1** “normal” spinel-type; **#2** and **#3** stripes parallel to $(\bar{1}11)^{SP}$ and $(1\bar{1}1)^{SP}$; **#4** is apparently “orthorhombic” pattern. Insets (bottom right): simulation and structural model in the proper direction for defect spinel structure type. **e)** Formation of (100) and (010) APBs with shift vectors of $\underline{r}_1$-$\underline{r}_4$. All four types of patterns from **d**) can be produced by overlapping of domains in $[110]^{SP}$ projection connected by APBs with different shift vectors. **f)** Schematic image shows the orientation of the γ and β phases. Pale red and blue planes represent the APBs parallel to $(100)^{SP}$ and $(010)^{SP}$ which has a 45° tilt respect to the surface of the substrate. $(001)^{SP}$ APBs are not drawn, since their presence is not supported by the data.

All these observations confirm the presence of APBs instead of ordered domains or overlapping ordered domains. The size of the domains can be maximum a few (0.5-3) nm, since only the overlapping of them can be acquired even in the thinnest (<10 nm) part of the focused ion beam (FIB) lamella. The extent of the APB defect is similar. The focal depth in HAADF STEM imaging with probe corrected microscope is also a few (~5) nm.

For {100}-type APBs, all twelve $<110>^{SP}$-type orientations of overlapping domains connected by an APB must be considered; **Table S4** lists all combinations and the resulting projected patterns. All experimental patterns (#1-#4) are reproduced by overlapping domains connected by the APBs highlighted in red in Table S4. For these APBs, the (100) and (010) boundary planes are inclined both to the substrate surface and to the plane of the FIB lamella (Figure 1f), therefore only overlapping domains can be imaged. The situation is different for (001) APB, which is perpendicular to the substrate surface and the plane of the FIB lamella (Figure 1f). From $[110]^{SP}$ direction (001) APBs appear as “normal” spinel like patterns separated by clear APBs ( for orientations see lines in Table S4 highlighted in blue), however yet no such boundaries were detected in any sample. More reasons can cause the lack of imaged (001) APB in $[110]^{SP}$ zone axis: i) the extent of the APB plane is small and it is randomly distributed in the structure, therefore they could be imaged only in overlapping; ii) the more reliable interpretation is that implantation creates APBs only on the {100} planes inclined at 45° to the surface, that is, (100), $(\bar{1}00)$, (010) and $(0\bar{1}0)$, and not on (001) and $(00\bar{1})$, which lie within 7° of the pathway of implantation (see Figure 1f for geometry of the sample). (100) and (010) APBs could be also detected from [001] projection, however the overlapping of the small domains connected by randomly distributed and small-scale APBs produces complex [001]-projected contrast even in the thinnest regions of the lamellae. Therefore, we conclude that the γ layer consists of small volumes of spinel-like ($\mathrm{F}d\bar{3}m$) single crystals which are separated by APBs. Treating the sample as a single crystal, as is commonly assumed in conventional X-ray structure determinations, could lead to apparent pseudosymmetries such as $\mathrm{C}2/c$, $\mathrm{I}4_1/amd$, or $\mathrm{F}d\bar{3}m$, depending on the orientation and distribution of APBs. For further explanations of pseudosymmetry see Supporting Information (**S1.1-2**).

## 2.2 Vacancy ordering at APBs connecting β to γ

Figure 2a**.** represents the structural model of the APB in polyhedral representation. At the boundary, two tetrahedral (T) and two octahedral (O) sites would give rise to unphysically short Ga–Ga distances. Consequently, two of these sites must remain vacant to avoid face-sharing between Ga-occupied polyhedra, which results $16\square^{3+}$ at an APB (Figure 2b). Hypothetically if APBs at the distance of 3/4a (~6.2Å) were assumed, this would mean that all other cation sites

would be fully occupied and all the vacancies at APBs fulfil the charge balance requirements of Ga:O=2:3. This means that vacancies in the structure accumulate at APBs. The absence of extra ordering reflections in SAED patterns and FFTs (Fig. 1c) indicates that the APBs are randomly distributed in the as-implanted sample. In the 300°C annealed samples in directions of {100} rather diffuse maxima were observed (Figure S1) meaning the partial or start of ordering of APBs (*i.e.* vacancies).

Ordering scheme of vacancies at the APB can be different (2□ on T, 2□ on O, or mixed with different patterns). Figure 2c represents one such ordering scheme of vacancies at the APB in $[100]^{SP}$ projection, which is structurally almost identical to the (100) polyhedral layer of β in $[021]^{\beta}$ projection, where the connection and run of octahedra is the same. This implies that APBs can be the starting points/planes of phase transformations. Further evidence from the 700 °C-annealed samples is presented below (section 3).

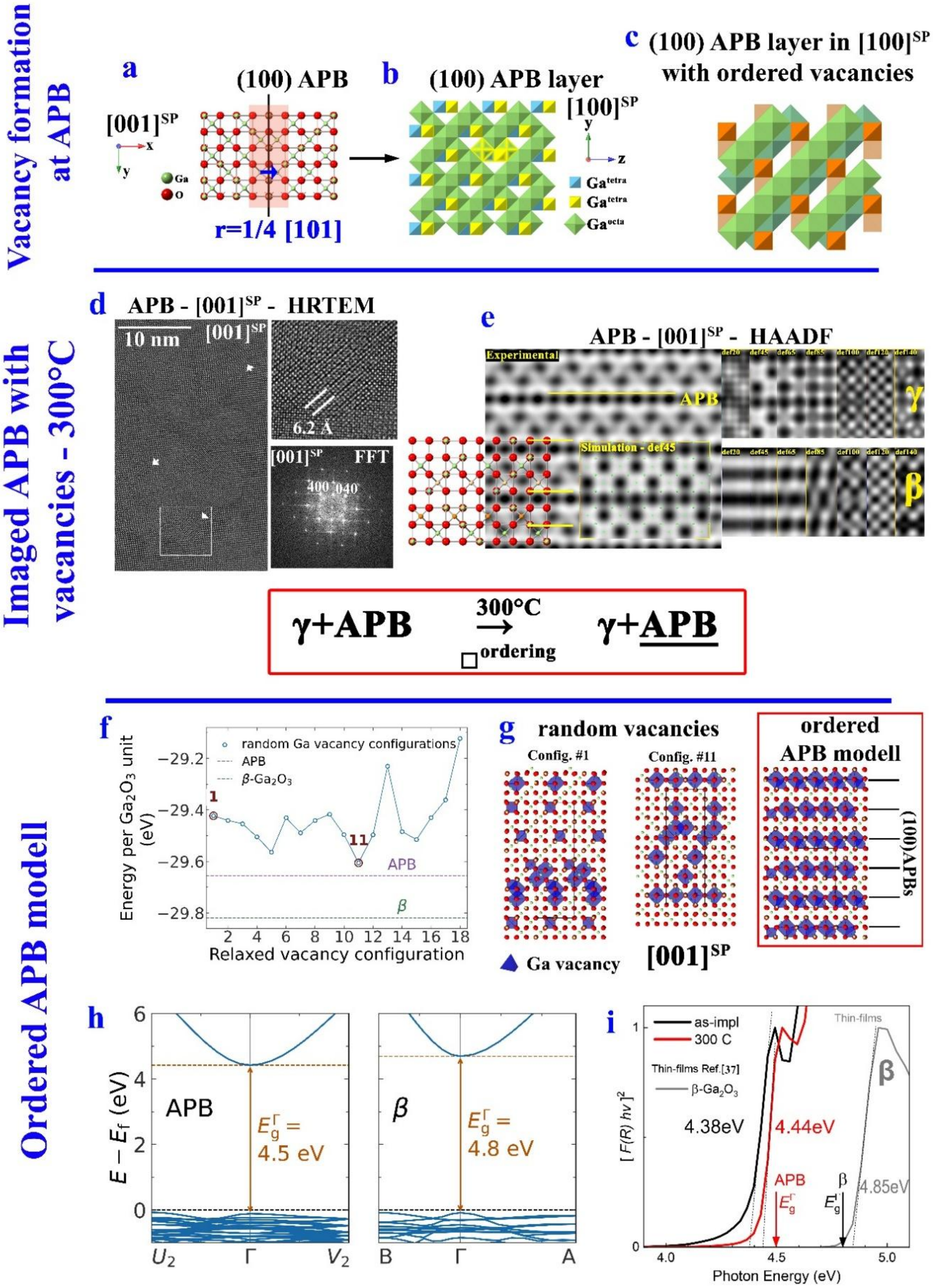

**Figure 2: Vacancy ordering at APB. a)** Structural model of APB parallel to (100) with ¼[101] shift in $[001]^{SP}$ projection. **b)** Two polyhedral layers thick (100) APB layer in $[100]^{SP}$ projection. Highlighted octa- (O) and tetrahedral (T) positions results too close Ga-Ga distances (face-sharing), therefore they must host vacancies (□). **c)** Two polyhedral layers thick (100) APB layer in $[100]^{SP}$ projection with vacancies showing the ordering scheme at the APB. **d)** HRTEM image from the very edge of the 300°C annealed sample, with the corresponding FFT. Striped densities at the distance of ~6.2 Å can be seen signed by white arrows. **e)** Experimental c-HAADF STEM image from striped region in d) in $[001]^{SP}$ projection. For comparism HAADF image simulations for defocal series for $(100)^{SP}$ APB (upper) and for $[021]^{β}$ (lower) for Themis TEM were done. Simulation

for $(100)^{SP}$ APB fits well with the experimental image. **f)** Comparing the energies of random Ga vacancies in an $Fd\bar{3}m$ cell with the ordered APB geometry. **g)** Structural models for $Fd\bar{3}m$ structures with random vacancies (Configurations #1 and #11) and for ordered APB modell. Blue polyhedra show the vacancies in the structure. In ordered APB structure vacancies accumulates on the APB planes. **h)** HSE-level band structure calculation around the Γ point for the ordered APB and β phases, showing distinct bandgap values. **i)** Optical bandgaps derived from diffuse-reflectance spectroscopy (DRS) measurements, compared with HSE-level DFT calculations. Absorption-edge spectra of the as-implanted and 300 °C-annealed samples are shown as Tauc plots for direct optical transitions; straight lines intersecting with the photon energy axis define the absorption-edge positions. For clarity, the lowest-energy absorption-edge onset is enlarged in the Tauc plot. In addition, the absorption edges of pure-phase β-$Ga_2O_3$ thin-films are included as references.[37]

In the thinnest regions of the 300 °C-annealed sample, ordered APBs could be resolved directly in a region of maximum 1–2 nm, where striped contrast at the distance of ~6.2 Å (Figure 2d) is visible. In order to determine whether these features correspond to APBs or the first precipitates of β-phase, defocus series of HAADF images were simulated for i) β-phase in [021] projection and ii) for a model with $Fd\bar{3}m$ structure motifs combined with (100)APB inside containing vacancies and were compared with our symmetry averaged experimental c-HAADF image (Figure 2e). Close to optimum defocus, the APB model reproduces the experimental image well.

Therefore, in 300°C annealed samples APBs started to be more ordered in the structure and in extremely small volume a few of them could be acquired/resolved. Start of ordering of APBs can be also surmised on FFT in [001] projection, where weak diffuse maxima can be implied in [100] and [010] directions (Figure S1).

## 2.3 DFT modelling and optical properties

To model the system, we assume, for simplicity, a periodic array of APBs oriented along a single direction. Introducing a (100) APB at intervals of ¾**a** (~6.2 Å) yields a periodic supercell with a length of 3**a** (~24 Å). The resulting 3**a** × **a** × **a** supercell (24 Å × 8 Å × 8 Å) contains four distinct APBs. Due to symmetry considerations in the ordered APB arrangement a half-cell (12 Å × 8 Å × 8 Å), containing only two APBs, is allowed to use for our DFT calculations. Each APB layer accommodates two Ga vacancies (2□), resulting in a total of four vacancies (4□) in the above simulation cell. Consequently, all other Ga sites remain fully occupied, while vacancies accumulate exclusively at the APB planes, preserving the overall charge balance. Our DFT structural relaxations confirm the stability of this ordered vacancy arrangement at the APB planes (Figure 2g, with vacancies indicated by blue polyhedra).

To compare the energetics of the ordered APB phase with those of disordered γ-$Ga_2O_3$, we generated 18 random Ga-vacancy configurations based on the $Fd\bar{3}m$ structure by removing

Ga atoms from the 8a and 16d Wyckoff sites. We find that all generated configurations have higher energies than the ordered APB phase after relaxation (Figure 2f), with vacancies at the 8a sites being the least energetically favorable (Configurations #12–18). Interestingly, the lowest-energy random-vacancy configuration (Configuration #11) already exhibits some degree of vacancy ordering, whereas such ordering is absent in higher-energy configurations, such as Configuration #1 (Figure 2g). This suggests that vacancy ordering plays an important role in lowering the total energy. Although previous studies considered a much larger set of possible Ga-vacancy configurations, including those involving additional Wyckoff sites (48f)[31], almost all their reported energies lie above that of our ordered APB phase, with only their lowest-energy configuration exhibiting comparable energy. These findings further support the energetic favorability of ordered APB arrangements within $\gamma$-$Ga_2O_3$. We also compared the energy of the ordered APB phase with those of the known $Ga_2O_3$ polymorphs, including the $\beta$, $\alpha$, and $\kappa$ phases. As expected, the ordered APB phase has a higher total energy per formula unit (f.u.) (−29.65 eV/f.u.) than the thermodynamically stable $\beta$ phase (−29.82 eV/f.u.). However, its energy is close to that of the $\alpha$ phase (−29.69 eV/f.u.), indicating a similar degree of energetic stability.

In addition to the real-space HRTEM evidence for the presence of APBs, we performed optical measurements on samples containing ordered APBs. These measurements reveal an optical bandgap of 4.4 eV (Figure 2i), considerably lower than the well-established value of 4.8–5.0 eV for the $\beta$ phase.[32-35] This distinct bandgap provides a potential optical fingerprint of the APB-containing phase, distinguishing it not only from the $\beta$ phase, but also from the $\alpha$, $\kappa$ and $\gamma$ phases[36-37]. These findings are further supported by our HSE-level DFT calculations, which predict a direct bandgap of 4.5 eV at the $\Gamma$ point for the ordered APB phase (Figure 2h), in good agreement with the measured optical bandgap. Our reference HSE calculations for $\beta$-$Ga_2O_3$ yield a bandgap of 4.8 eV (Figure 2h), consistent with the experimental values and with previous theoretical results.[38-39] We note that the bandgap of the APB phase is expected to be sensitive to anisotropic strain, which modifies the interatomic distances and thereby the Ga–O orbital hybridization, as previously demonstrated for $\beta$–$\gamma$ interfaces.[40] Small variations in the lattice parameters, whether arising from the choice of functional or from epitaxial strain in the films, may therefore shift the absolute bandgap values, without affecting the qualitative picture.

## 2.4. APBs as starting nucleation surfaces for β phase

In samples annealed at 700°C the first nanocrystals of $\beta$ have begun to appear (**Figure 3e-i**). Viewed along $[110]^{SP}$, they are predominantly oriented along $[132]^{\beta}$ and $[1\bar{3}2]^{\beta}$. $\beta$ nanocrystals emerge directly from APBs with orientations directly dictated by the APB geometry appeared in γ, as shown above: $[132]^{\beta}/[1\bar{3}2]^{\beta} \parallel [110]^{SP}$ and $[021]^{\beta} \parallel [100]^{SP}$ (Figure 3a-d). A similar orientational relationship was reported by[28], although the role of APBs and vacancies were not discussed and not modelled at all. Within the β domains close-packed pseudo cubic $(20\bar{1})^{\beta}$ layers are parallel to the close packed $(111)^{SP}$ layers (**Figure S6**). The 800 °C-annealed sample shows similar structural and textural features, with enlarged β domains (Figure 3i). Structural relationship and texture are further detailed in the Supporting information (**S2.1, Figure S6**) for these two annealed samples.

## 2.5. Ni stabilizes $NiGa_2O_4$ spinel at high temperatures

After annealing at 1100 °C, the layer consists of two sublayers (**Figure 4a-b**): i) lower part **(**area #1 in Figure 4a) is epitaxial single crystalline β having the same orientation as the substrate; ii) whereas the upper part (area #2 in Figure 4a) is textured β only containing detectable Ni, that accumulates in relict γ grains, forming a real spinel-type γ-$NiGa_2O_4$ (Figure 4c-e). Figure 4e shows a typical grain boundary between $[110]^{\gamma\text{-}NiGa2O4}$ and $[001]^{\beta}$. In sample annealed at 1200°C the entire layer is epitaxial β (Figure 4f). Relicts of cubic, spinel-type γ-$NiGa_2O_4$ form lens-shaped grains at the surface of the sample (Figure 4f-g) to minimize their surface energy. EDS mapping along [112] projection indicates that Ni and Ga are randomly distributed over the O(+T) and T positions giving the approximate formula: $(Ga_{0.67}Ni_{0.33})^{T}(Ga_{0.67}Ni_{0.33})_2{}^{O}O_4$ (Figure 4h-i, for details see Supporting Information **S2.2**).

Above 800-1000°C Ni plays an important role in structural evolution, since incorporation and enrichment of Ni in the spinel structure stabilize the γ-$NiGa_2O_4$-phase even at high temperature, since both the 8a and 16d Wyckoff sites are fully occupied. Besides, γ-$NiGa_2O_4$ is a known wide bandgap (3.6–4.1 eV), transparent semiconductor[41].

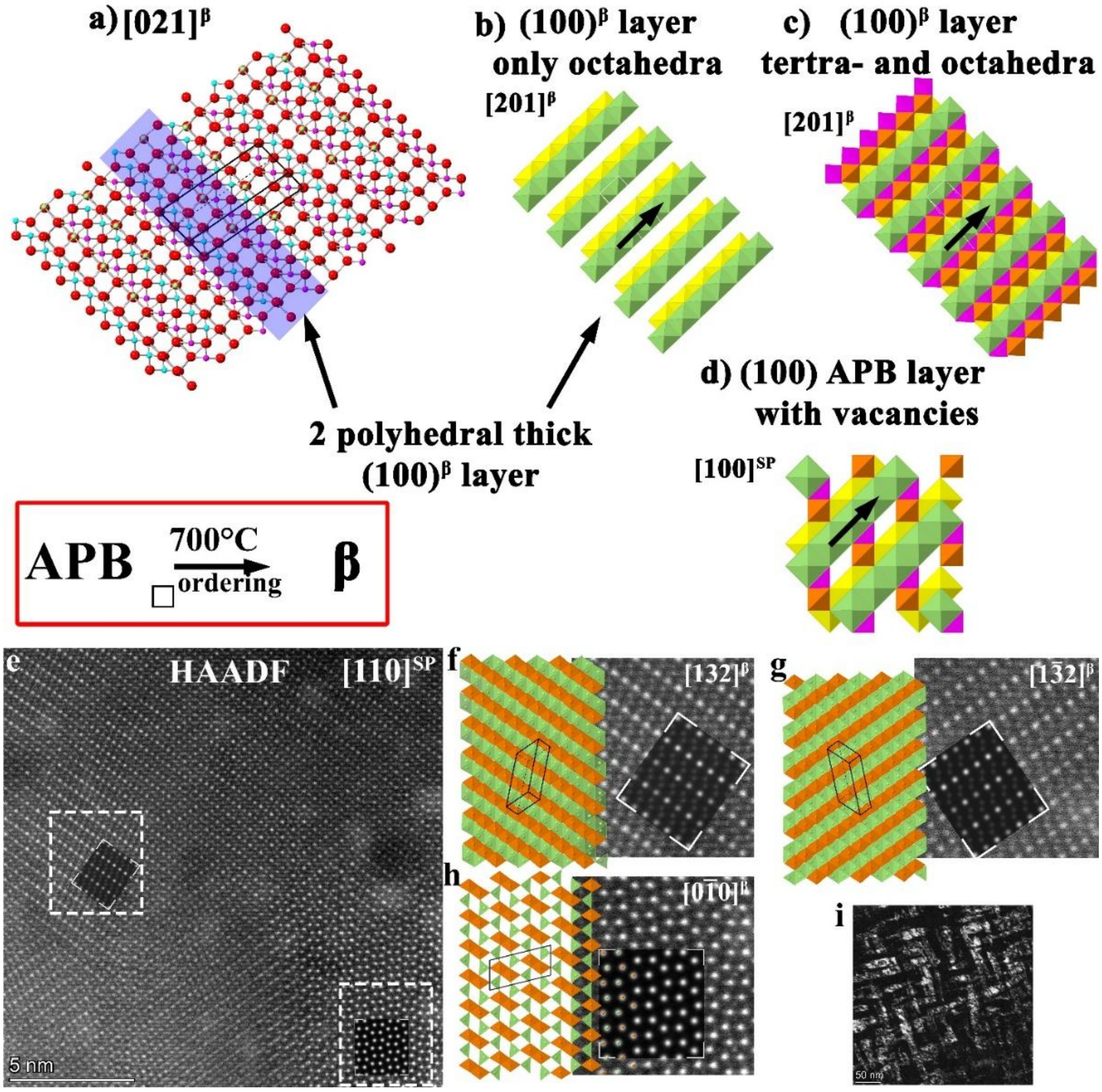

**Figure 3**: **Transformation to β phase at the APBs. a)** β phase in [021] projection. (100) polyhedral layer is highlighted. **b)** The highlighted $(100)^{\beta}$ layer in [201] projection without tetrahedra. and **c)** with tetrahedral below and above the two octahedral layers. **d)** $(100)^{SP}$ APB layer in $[100]^{SP}$ projection with vacancies, that is very similar to $(100)^{\beta}$ layer (**b**). **e)** Experimental raw HAADF image from 700°C annealed sample in $[110]^{SP}$ projection. The first precipitates of β phase appeared in close relationship with γ (see orientations). Merge of experimental image, simulation and structural model for $[132]^{\beta}$ **(f)**, for $[1\bar{3}2]^{\beta}$ **(g)** and for $[0\bar{1}0]^{\beta}$ **(h)** projections. **i)** DF TEM image from planview sample of 800°C annealed sample showing the enlargement of the β domains. Here the large surfaces are parallel to $(20\bar{1})^{\beta}$.

## 3. Conclusion

Our results establish the structural pathway by which ion implantation converts $\beta$-$Ga_2O_3$ into an epitaxial cubic defect-spinel ($Fd\bar{3}m$) γ phase and by which this phase reverts to $\beta$-$Ga_2O_3$ upon annealing. The key structural element is a network of {100} APBs that act as sinks for the structural Ga vacancies. In the as-implanted state, these boundaries are randomly distributed on {100} planes; annealing at 300 °C initiates their ordering, as indicated by diffuse ⟨100⟩ maxima in FFTs and by direct imaging of ordered APBs in very small volumes. DFT calculations on a periodic supercell of ordered APBs confirm that the vacancy-ordered APB configuration is stable showing an anisotropic lattice distortion**Hiba! A hivatkozási forrás nem található.**. We further show that this configuration is energetically favoured over random vacancy distributions, with a stability comparable to that of $\alpha$-$Ga_2O_3$. The calculated direct bandgap of 4.5 eV agrees well with the measured optical bandgap of 4.4 eV, suggesting that ordered APBs provide a distinct structural origin for the modified optical properties of $\gamma$-$Ga_2O_3$.

The local polyhedral topology produced by vacancy ordering at the APBs closely resembles that of the (100) layer of $\beta$-$Ga_2O_3$, including the parallel chains of octahedra (Figure 3a–d). This crystallographic relationship explains why $\beta$ nanocrystals nucleate directly at the APBs and adopt orientations prescribed by the boundary geometry implemented to $\gamma$ structure. In contrast to transition aluminas and iron oxides, in which vacancy-ordered intermediate phases such as $\delta$- and $\theta$-$Al_2O_3$ or maghemite-type structures can form extended domains[22-24], we found no evidence of such intermediate phases under our experimental conditions; instead, the $\beta$ phase develops directly at the APB planes. This does not exclude their formation in $Ga_2O_3$ prepared by other methods, but it emphasizes the need to examine several characteristic zone axes of the spinel structure to assess its real 3D structure. Pseudosymmetry is an important related issue: averaging over APB-separated domains leads apparent lower-symmetry space groups, such as $\mathrm{I}4_1/amd$ or $\mathrm{C}2/c$, with apparent partial occupancies and apparent Wyckoff sites (**Supporting Information 1.1-2**). Our structural model, with APBs on (100) and (010), is also consistent with the anisotropic in-plane strain measured by four-dimensional electron diffraction on the same as-implanted, 300 °C- and 700 °C-annealed samples along $[001]^{SP}$ and $[110]^{SP}$ [30]. Above 800-1000°C Ni plays important role in textural evolution, since with its accumulation in $\gamma$ structure and forming real spinel-type wide bandgap semiconductor $NiGa_2O_4$ phase, it stabilizes its structure even at high temperature (up to 1200°C). The next flowchart summarizes the structural evolution of implanted single crystalline beta-$Ga_2O_3$ with annealing.

$$\beta^{(010)} \xrightarrow{\substack{Impl. \\ -ordering}} \gamma + APB \xrightarrow{\substack{300°C \\ -ordering}} \gamma + \underline{APB} \xrightarrow{\substack{700-800°C \\ -ordering}} \beta^{tx} + \gamma + APB \xrightarrow{1000°C<}$$

$$\xrightarrow{1000°C<} \beta^{(010)} + NiGa_2O_4^{\gamma}$$

More broadly, our results identify vacancy-ordered APB networks as the structural motif that links the defect-spinel and monoclinic polymorphs of $Ga_2O_3$ and that governs polymorph stability, strain evolution and high-temperature phase selection. Because the APB-related bandgap differs from those of the other $Ga_2O_3$ polymorphs, controlling the density and ordering of APBs, for example through the implantation and annealing conditions, offers a route to engineering the optical properties of ultrawide-bandgap oxides. Similar APB-mediated pathways may also be relevant to other defect spinels, such as the transition aluminas and iron oxides.

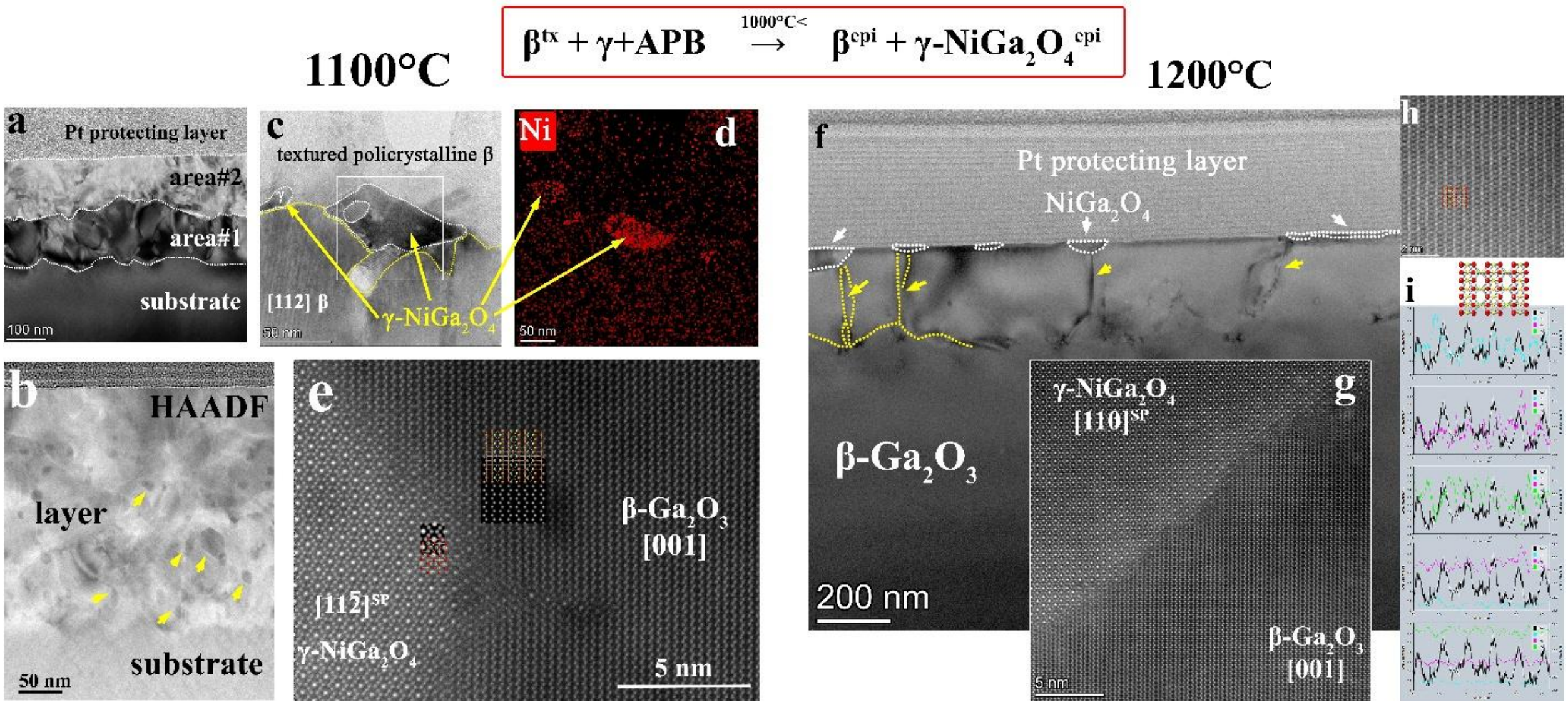

**Figure 4: The role of Ni at 1100-1200°C a)** BF TEM overview image from sample annealed at 1100°C. The layer consists of two sublayers: area#1 and #2. **b)** Overview HAADF image show forming of negative crystal-shaped holes originating from the ΔV during γ→β phase transformation c) TEM image showing the in $\gamma\text{-}NiGa_2O_4$ grain from the interface region between area #1 and #2. **d)** Ni elemental map from region on **c)** showing that Ni accumulates in $\gamma\text{-}NiGa_2O_4$ grains. **e)** Atomic resolution HAADF image with simulation structural model insets showing the interface between $\gamma\text{-}NiGa_2O_4$ and $\beta\text{-}Ga_2O_3$. **f)** Overview BF TEM image from sample annealed at 1200°C. The full layer is β having the same orientation as the substrate. Spinel-type $\gamma\text{-}NiGa_2O_4$ accumulates at the surface in lens-like grains. Yellow dots and arrows show the channels of the upward diffusion of Ni. **g)** Atomic resolution HAADF image show the clear and sharp interface between $\gamma\text{-}NiGa_2O_4$ and β. **h)** HAADF image from $\gamma\text{-}NiGa_2O_4$ in $[11\bar{2}]$ direction. **i)** Integrated line profiles collected along the (111) planes (see **c**). Ni and Ga seems to be randomly distributed between the T and O(+T) layers.

## 4. Methods

Commercial (010) oriented $\beta\text{-}Ga_2O_3$ single crystals obtained from Tamura Corp were used. The γ/β $Ga_2O_3$ double layer structures were formed by means of RT bombardment with 400 keV $^{58}Ni^+$ ions to a dose of $1×10^{16}$ $cm^{-2}$. The ion irradiation was performed maintaining 7° off-angle orientation from normal direction to minimize channeling and the ion flux was kept constant at $5×10^{12}$ at/($cm^2$s). Subsequently, such γ/β bilayers were isochronically (30 min) annealed in the range of 150–1200 °C in air using a conventional tube furnace.

TEM lamellae were prepared with a Thermo Fisher Scientific Scios 2 Dual Beam microscope. The detailed preparation protocol was developed just for these types of samples to reduce any artefact below the observable level. To compare, samples were also prepared by conventional Ar-ion milling using Technoorg Linda Ion Millers.

Experimental data were collected using a Cs-corrected Titan Themis G2 200 STEM equipped with an X-FEG gun and CETA16 CMOS camera. STEM images were recorded with a high-angle annular dark-field (HAADF) detector. Atomic resolution HAADF images from samples in $[110]^{SP}$ zone axis were acquired by double-corrected TFS Spectra operated at 200 kV. The annular dark-field images were recorded with Panther STEM detector and processed with TFS' Velox software. Data and image processing was done using Velox software, Digital Micrograph, CRISP Software package[29]. Modelling of the structures was done in Crystal Maker and simulations were carried out in JEMS[42].

First-principles calculations were carried out within the framework of density functional theory (DFT) as implemented in the VASP package[43]**Hiba! A hivatkozási forrás nem található.**. The plane-wave basis set and projector augmented-wave method[44] were employed. The structural relaxations were performed using the Perdew–Burke–Ernzerhof (PBE) exchange–correlation functional[45]. Atomic positions were relaxed using the conjugate gradient algorithm until all forces were smaller than 0.02 eV/Å. The plane-wave cutoff energy was set to 500 eV and Ga 3d electrons were explicitly treated as valence electrons. Random Ga vacancies and APB geometry calculations were performed in rectangular supercells with lattice constants a = 8.23 Å, b =24.714 Å (12.345 Å for APB) and c=8.23 Å. Brillouin zone was sampled using a 3 × 1 (2) × 3 Monkhorst–Pack k-point mesh[46]. The reference $Ga_2O_3$ phases (β, α, and κ, ICSD# 290282, #34243, #14747 respectively) were carried out with similar k-space accuracy. The electronic properties of the APB and β phases were calculated using the HSE06 hybrid exchange-correlation functional[47-48] on PBE-optimized structures. The fraction of screened Hartree-Fock exchange was set to 32%, as in previous computational studies[38,49] that reproduced the experimental bandgap of $Ga_2O_3$.

Optical absorption properties were measured at room temperature using a UV-Vis spectrophotometer (Thermo Scientific, EVO600) equipped with a diffuse-reflectance spectroscopy (DRS) module (Harrick Praying Mantis™ Diffuse Reflection Accessory), which enables probing of absorption in the near-surface region relevant to ion-implanted layers. Optical bandgaps were determined from Tauc plot analysis of the absorption-edge spectra represented by Kubelka-Munk function F(R)[50].

## Acknowledgement

This work was supported by the National Research, Development and Innovation Office (NKFIH) in Hungary, through ADVANCED NKKP 152987, TKP2021-NKTA-05, TKP2021-NVA-03 and FK-142985.

This work contains results obtained from part of the experiments performed at the Ernst Ruska-Centre (ER-C) for Microscopy and Spectroscopy with Electrons at the Forschungszentrum Jülich (FZJ) in Germany. The ER-C beam-time access was provided via the Transnational Access in the frame of ReMade-at-ARI Project (No27704).

The DIOGO project in the frame of the FRIPRO Program (Research Council of Norway Project No. 351033) is acknowledged for financial support. The Research Council of Norway is also acknowledged for the support to the Norwegian Micro- and Nano-Fabrication Facility, NorFab, project number 349807.

I.C., P.V. and M.Sz. acknowledges support from the János Bolyai Research Scholarship of the Hungarian Academy of Sciences. We acknowledge computational resources provided by Komondor HPC (Hungary). We especially thank to Noémi Szász for careful sample preparation.

## References

1. J. Y. Tsao, S. Chowdhury, M. A. Hollis, et al., “Ultrawide-Bandgap Semiconductors: Research Opportunities and Challenges,” *Advanced Electronic Materials* 4, no. 1 (2018): 1600501.
https://doi.org/10.1002/aelm.201600501

2. S. J. Pearton, J. Yang, P. H. Cary, et al., “A Review of $Ga_2O_3$ Materials, Processing, and Devices,” *Applied Physics Reviews* 5, no. 1 (2018): 011301.
https://doi.org/10.1063/1.5006941

3. M. J. Tadjer, “Toward Gallium Oxide Power Electronics,” *Science* 378, no. 6621 (2022): 724–725.
https://doi.org/10.1126/science.add2713

4. X. Chen, F. Ren, S. Gu, and J. Ye, “Review of Gallium-Oxide-Based Solar-Blind Ultraviolet Photodetectors,” *Photonics Research* 7, no. 4 (2019): 381–415.
https://doi.org/10.1364/PRJ.7.000381

5. R. Zhu, H. Liang, S. Liu, et al., “Non-Volatile Reconfigurable Spin-Wave Logic,” *Nature Communications* 14 (2023): 5396.
https://doi.org/10.1038/s41467-023-40938-y

6. H. Y. Playford, A. C. Hannon, E. R. Barney, and R. I. Walton, “Structures of Uncharacterised Polymorphs of Gallium Oxide from Total Neutron Diffraction,” *Chemistry – A European Journal* 19, no. 8 (2013): 2803–2813.
https://doi.org/10.1002/chem.201203359

7. I. Cora, F. Mezzadri, F. Boschi, et al., “The Real Structure of $\varepsilon$-$Ga_2O_3$ and Its Relation to $\kappa$-Phase,” *CrystEngComm* 19, no. 11 (2017): 1509–1516.
http://dx.doi.org/10.1039/c7ce00123a

8. T. Kato, H. Nishinaka, K. Shimazoe, K. Kanegae, and M. Yoshimoto, “Improvement of Crystallinity of Mist CVD-Grown $\kappa$-$Ga_2O_3$ Epilayers on $Al_2O_3$ Substrates,” *ACS Applied Electronic Materials* 5, no. 3 (2023): 1715–1721.
https://doi.org/10.1021/acsaelm.2c01750

9. L. Li, W. Wei, and M. Behrens, “Synthesis and Characterization of $\alpha$-, $\beta$-, and $\gamma$-$Ga_2O_3$ Prepared from Aqueous Solutions by Controlled Precipitation,” *Solid State Sciences* 14, no. 7 (2012): 971–981.
https://doi.org/10.1016/j.solidstatesciences.2012.04.037

10. D. Gentili, M. Gazzano, M. Melucci, D. Jones, and M. Cavallini, “Polymorphism as an Additional Functionality of Materials for Technological Applications at Surfaces and Interfaces,” *Chemical Society Reviews* 48, no. 9 (2019): 2502–2517.
https://doi.org/10.1039/c8cs00283e

11. T. Yoo, X. Xia, F. Ren, et al., “Atomic-Scale Characterization of Structural Transformations in $Ga_2O_3$,” *Applied Physics Letters* 121, no. 7 (2022): 072111.
https://doi.org/10.1063/5.0099915

12. H.-L. Huang, C. Chae, J. M. Johnson, et al., “Atomic-Scale Structure of $\gamma$-$Ga_2O_3$ and Its Transformation to $\beta$-$Ga_2O_3$,” *APL Materials* 11, no. 6 (2023): 061113.
https://doi.org/10.1063/5.0134467

13. A. Azarov, J. García Fernández, J. Zhao, et al., “Universal Radiation Tolerant Semiconductor,” *Nature Communications* 14 (2023): 4855.
https://doi.org/10.1038/s41467-023-40588-0

14. J. Zhao, J. García-Fernández, A. Azarov, et al., “Crystallization Instead of Amorphization in Collision Cascades in Gallium Oxide,” *Physical Review Letters* 134, no. 12 (2025): 126101.
DOI: https://doi.org/10.1103/PhysRevLett.134.126101.

15. A. Y. Polyakov, A. A. Vasilev, A. I. Kochkova, et al., “Deep Centers and Electrical Properties of Proton-Irradiated $\beta$-$Ga_2O_3$,” *Journal of Materials Chemistry C* 12, no. 3 (2024): 1020–1031.
https://doi.org/10.1039/d3tc04171a

16. M. Zinkevich, F. M. Morales, H. Nitsche, et al., “Microstructural and Thermodynamic Study of $\gamma$-$Ga_2O_3$,” *Zeitschrift für Metallkunde* 95, no. 9 (2004): 756–762.
https://doi.org/10.1515/ijmr-2004-0143

17. H. Y. Playford, A. C. Hannon, M. G. Tucker, et al., “Characterization of Structural Disorder in $\gamma$-$Ga_2O_3$,” *The Journal of Physical Chemistry C* 118, no. 29 (2014): 16188–16198.
https://doi.org/10.1021/jp5033806

18. O. Nikulina, D. Yatsenko, O. Bulavchenko, G. Zenkovets, and S. Tsybulya, “Debye Function Analysis of Nanocrystalline Gallium Oxide – $Ga_2O_3$,” *Zeitschrift für Kristallographie – Crystalline Materials* 231, no. 5 (2016): 261–266.
https://doi.org/10.1515/zkri-2015-1895

19. K. Pohl, “Hydrothermale Bildung von $\gamma$-$Ga_2O_3$,” *Naturwissenschaften* 55, no. 2 (1968): 82.
https://link.springer.com/article/10.1007/BF00599490#citeas

20. N. Daneu, A. Rečnik, T. Yamazaki, and T. Dolenec, “Structure and Chemistry of (111) Twin Boundaries in $MgAl_2O_4$ Spinel Crystals from Mogok,” *Physics and Chemistry of Minerals* 34, no. 4 (2007): 233–247.
https://link.springer.com/article/10.1007/s00269-007-0142-1#citeas

21. A. Rečnik, I. Nyirő-Kósa, I. Dódony, and M. Pósfai, “Growth Defects and Epitaxy in $Fe_3O_4$ and $\gamma$-$Fe_2O_3$ Nanocrystals,” *CrystEngComm* 15, no. 37 (2013): 7539–7547.
https://doi.org/10.1039/c3ce40873f

22. L. Kovarik, M. Bowden, A. Genc, et al., “Structure of $\delta$-Alumina: Toward the Atomic Level Understanding of Transition Alumina Phases,” *The Journal of Physical Chemistry C* 118, no. 31 (2014): 18051–18058.
https://doi.org/10.1021/jp500051j

23. L. Kovarik, M. Bowden, D. Shi, et al., “Unraveling the Origin of Structural Disorder in High Temperature Transition $Al_2O_3$: Structure of $\theta$-$Al_2O_3$,” *Chemistry of Materials* 27, no. 20 (2015): 7042–7049.
https://doi.org/10.1021/acs.chemmater.5b02523

24. L. Kovarik, M. Bowden, D. Shi, J. Szanyi, and C. H. F. Peden, “Structural Intergrowth in $\delta$-$Al_2O_3$,” *The Journal of Physical Chemistry C* 123, no. 14 (2019): 9454–9460.

https://doi.org/10.1021/acs.jpcc.8b10135

25. M. Mitome, S. Kohiki, T. Nagai, et al., “A Rhombic Dodecahedral Honeycomb Structure with Cation Vacancy Ordering in a γ-Ga2O3 Crystal.,” *Crystal Growth & Design* 13, no. 8 (2013): 3577–3581.
https://doi.org/10.1021/cg400542x

26. C. S. Chang, N. Tanen, V. Protasenko, et al., “γ-phase inclusions as common structural defects in alloyed $\beta$-$(Al_xGa_{1-x})_2O_3$ and doped $\beta$-$Ga_2O_3$ films” *APL Materials* 9, no. 5 (2021): 051119.
https://doi.org/10.1063/5.0038861

27. J. Tang, K. Jiang, S. D. House, et al., “Atomic-Scale Observation of Phase Transformation in $Ga_2O_3$,” *Applied Physics Letters* 123, no. 1 (2023): 012103.
https://doi.org/10.1063/5.0145076

28. J. García-Fernández, S. B. Kjeldby, L. J. Zeng, et al., “In Situ Atomic-Resolution Study of Transformations in Double Polymorph γ/β-$Ga_2O_3$ Structures,” *Materials Advances* 5, no. 9 (2024): 3824–3831.
https://doi.org/10.1039/d3ma01011b

29. S. Hovmöller, “CRISP: Crystallographic Image Processing on a Personal Computer,” *Ultramicroscopy* 41, no. 1–3 (1992): 121–135.
https://doi.org/10.1016/0304-3991(92)90102-P

30. J. L. Lábár, I. Cora, B. Pécz, A. Azarov, and A. Kuznetsov, “Local Deformations Quantified with the Common Sublattice Method,” *Nanoscale* 18 (2026): 2264–2276.
https://doi.org/10.1039/d5nr03934g

31. L. E. Ratcliff, T. Oshima, F. Nippert, et al., “Tackling Disorder in γ-$Ga_2O_3$,” *Advanced Materials* 34, no. 33 (2022): 2204217.
https://doi.org/10.1002/adma.202204217

32. F. Gucmann, P. Nádaždy, K. Hušeková, et al., “Thermal Stability of Rhombohedral α- and Monoclinic β-$Ga_2O_3$ Grown on Sapphire by Liquid-Injection MOCVD,” *Materials Science in Semiconductor Processing* 156 (2023): 107289.
https://doi.org/10.1016/j.mssp.2022.107289

33. D. Thapa, J. Lapp, I. Lukman, and L. Bergman, “Ultrawide Bandgap β-$Ga_2O_3$ Films: Optical, Phonon, and Temperature Response Properties,” *AIP Advances* 11, no. 12 (2021): 125022.
https://doi.org/10.1063/5.0074697

34. V. D. Wheeler, N. Nepal, D. R. Boris, et al., “Phase Control of Crystalline $Ga_2O_3$ Films by Plasma-Enhanced Atomic Layer Deposition,” *Chemistry of Materials* 32, no. 3 (2020): 1140–1152.
https://doi.org/10.1021/acs.chemmater.9b03926

35. H. Sun, K.-H. Li, C. G. T. Castanedo, et al., “HCl Flow-Induced Phase Change of α-, β-, and $ε-Ga_2O_3$ Films Grown by MOCVD,” *Crystal Growth & Design* 18, no. 4 (2018): 2370–2376.
https://doi.org/10.1021/acs.cgd.7b01791

36. L. T. Penman, R. E. Treharne, A. K. Rajagopal, et al., “Comparative Study of the Optical Properties of α-, β-, and κ-$Ga_2O_3$,” *Physica Status Solidi B* 262 (2025): 2400615.
https://doi.org/10.1002/pssb.202400615

37. A. Galeckas, A. Cernescu, A. Kaźmierczak-Bałata, et al., “Optical Library of $Ga_2O_3$ Polymorphs,” *arXiv* (2024): 2412.13987.
https://doi.org/10.48550/arXiv.2412.13987

38. H. Peelaers and C. G. Van de Walle, “Brillouin Zone and Band Structure of β-$Ga_2O_3$,” *Physica Status Solidi B* 252, no. 4 (2015): 828–832.
https://doi.org/10.1002/pssb.201451551

39. J. Zhang, J. Shi, D.-C. Qi, L. Chen, and K. H. L. Zhang, “Direct Determination of Band-Gap Renormalization in Degenerately Doped Ultrawide Bandgap β-$Ga_2O_3$ Semiconductor,” *Physical Review B* 106, no. 20 (2022): 205305.
https://doi.org/10.1103/PhysRevB.106.205305

40. H. Liu, Y. Wang, Z. Zhang, et al., “Band Offsets at β/γ-$Ga_2O_3$ Interface: A Comprehensive Ab Initio and Experimental Investigation,” *The Journal of Physical Chemistry C* 130 (2026): 7863–7873.
https://doi.org/10.48550/arXiv.2412.07576

41. J. García-Alonso, D. Maestre, E. Nogales, A. Cremades, and B. Méndez, “Study of $NiGa_2O_4$ Microneedles Grown by a Thermal-Evaporation Method,” *Journal of Alloys and Compounds* 919 (2022): 165718.
https://doi.org/10.1016/j.jallcom.2022.165718

42. P. A. Stadelmann, *JEMS: Electron Microscopy Software*., jems-saas.ch.

43. G. Kresse and D. Joubert, “From Ultrasoft Pseudopotentials to the Projector Augmented-Wave Method,” *Physical Review B* 59, no. 3 (1999): 1758–1775.
https://doi.org/10.1103/PhysRevB.59.1758

44. P. E. Blöchl, “Projector Augmented-Wave Method,” *Physical Review B* 50, no. 24 (1994): 17953–17979.
https://doi.org/10.1103/PhysRevB.50.17953

45. J. P. Perdew, K. Burke, and M. Ernzerhof, “Generalized Gradient Approximation Made Simple,” *Physical Review Letters* 77, no. 18 (1996): 3865–3868.
https://doi.org/10.1103/PhysRevLett.77.3865

46. H. J. Monkhorst and J. D. Pack, “Special Points for Brillouin-Zone Integrations,” *Physical Review B* 13, no. 12 (1976): 5188–5192.
https://doi.org/10.1103/PhysRevB.13.5188

47. J. Heyd, G. E. Scuseria, and M. Ernzerhof, “Hybrid Functionals Based on a Screened Coulomb Potential,” *The Journal of Chemical Physics* 118, no. 18 (2003): 8207–8215.
https://doi.org/10.1063/1.1564060

48. A. V. Krukau, O. A. Vydrov, A. F. Izmaylov, and G. E. Scuseria, “Influence of the Exchange Screening Parameter on the Performance of Screened Hybrid Functionals,” *The Journal of Chemical Physics* 125, no. 22 (2006): 224106.
https://doi.org/10.1063/1.2404663

49. A. Kyrtsos, M. Matsubara, and E. Bellotti, “On the Feasibility of p-Type $Ga_2O_3$,” *Applied Physics Letters* 112, no. 3 (2018): 032108.
https://doi.org/10.1063/1.5009423

50. M. L. Myrick, M. N. Simcock, M. Baranowski, et al., “The Kubelka-Munk Diffuse Reflectance Formula Revisited,” *Applied Spectroscopy Reviews* 46, no. 2 (2011): 140–165.
https://doi.org/10.1080/05704928.2010.537004

## Author contributions

Experimental measurements were conducted by I.C., A.K., A.G.. Implantation of the sample was done by A.A. P.V. and M.Sz. performed the DFT calculations and interpretations. I.C. carried out the TEM data analysis, simulations and interpretation. B.P., A.K., Zs.F. conceived and coordinated the project. I.C. and P.V. wrote the manuscript with the reviewing and editing work of Zs.F, B.P., A.K, M.Sz.. All authors have read and agreed to the published version of the manuscript.

## Data availability

The authors confirm that the data supporting the findings of this study are available within the article and/or its supplementary materials.

## Competing interests

The authors declare no competing interests.

# From Structural Stabilization to Phase Transformation: the Role of Antiphase Boundaries in $\gamma$-$Ga_2O_3$

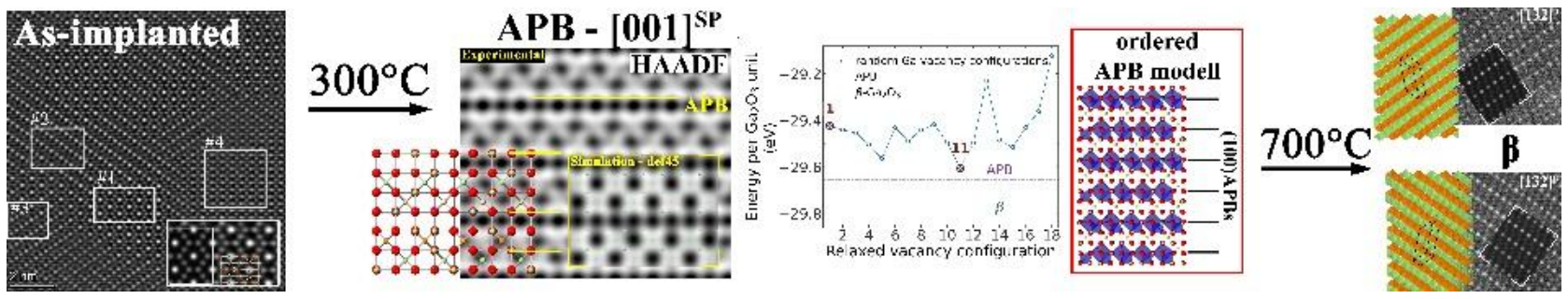

Ni implantation in $\beta$-$Ga_2O_3$ induces an epitaxial cubic $\gamma$-phase with vacancy-rich antiphase boundaries (APBs). Combining advanced electron microscopy and DFT, we reveal their atomic structure and role in stabilizing polymorphs. APBs guide the $\gamma \rightarrow \beta$ transformation, influence nanocrystal orientation, and govern high-temperature phase evolution, offering new opportunities for tailoring the optical properties of ultrawide-bandgap oxides.